\documentclass[10pt,journal,letterpaper]{IEEEtran}
\usepackage{amsmath,amssymb}
\usepackage{newtxtext,newtxmath}
\usepackage{cite,graphicx,booktabs,array,url}
\usepackage[hidelinks,bookmarksnumbered=true]{hyperref}
\newcommand{\F}{\ensuremath{F_1}}
\newcommand{\macro}{macro-\F}
\newcommand{\field}[1]{\texttt{\footnotesize #1}}
\newcommand{\tnote}[1]{\par\smallskip\begin{minipage}{\linewidth}\footnotesize #1\end{minipage}}
\newcommand{\preprinttitle}{A NetFlow Benchmark House of Cards? Cumulative Feature Ablation in Intrusion Detection}
\hypersetup{pdftitle={\preprinttitle},pdfauthor={Lilia-Eliana Popescu-Apreutesei, Mihai-Sorin Iosupescu, and Sabina-Cristiana Necula},
 pdfsubject={Preprint on benchmark validity in flow-based network intrusion detection},
 pdfkeywords={NetFlow, network intrusion detection, feature ablation, benchmark validity, shortcut learning}}
\begin{document}
\title{A NetFlow Benchmark House of Cards?\\Cumulative Feature Ablation in Intrusion Detection}
\author{Lilia-Eliana~Popescu-Apreutesei, Mihai-Sorin~Iosupescu, and Sabina-Cristiana~Necula%
\thanks{The authors are with the Department of Accounting, Business Informatics and Statistics, Faculty of Economics and Business Administration, Alexandru Ioan Cuza University of Ia\textcommabelow{s}i, Ia\textcommabelow{s}i, Romania.}}
\markboth{Preprint, December 2026}{Popescu-Apreutesei, Iosupescu, and Necula: A NetFlow Benchmark House of Cards?}
\maketitle

\begin{abstract}
A field that separates attack traffic from benign traffic in flow-based network intrusion detection can also reflect the service layout or attack schedule of the benchmark. We examine how much of the reported NetFlow score survives the cumulative removal of service and protocol information, stack and application metadata, and absolute capture time. The study covers four benchmark families, three NetFlow generations and nine classifiers evaluated separately for binary and multiclass classification. The 648 evaluations form 216 score traces. Median attack-class F1 changed from 0.9940 to 0.9924, while median multiclass macro-F1 changed from 0.4809 to 0.3569. The net drop was larger for multiclass classification in 17 of 24 comparisons by dataset release and model family. When we summed the declines across stages without offsetting them against gains, the number rose to 21. For the neural networks in the third generation, removing the two timestamps coincided with median within-classifier drops in multiclass macro-F1 of 0.2653 on ToN-IoT and 0.2545 on CICIDS2018. On BoT-IoT, both model families obtained higher median multiclass scores after the same removal. Because duplicate removal followed feature selection, different flows could enter the scoring partitions at successive stages. The neural networks and XGBoost also used these partitions for early stopping. Under this protocol, we cannot determine how much of each decline was due to the removed fields alone.
\end{abstract}

\begin{IEEEkeywords}
Benchmark validity, feature ablation, NetFlow, network intrusion detection, shortcut learning.
\end{IEEEkeywords}

\section{Introduction}
\IEEEPARstart{F}{low-based} network intrusion detection systems (NIDS) can obtain near-saturated binary classification scores on benchmark datasets \cite{r18,luay26}. Such scores may suggest that a model has learned malicious traffic behavior. That interpretation depends on the feature space. If service layout, protocol metadata or absolute capture time align with the labels, part of the score may come from benchmark-specific cues \cite{r10,r11,luay26}.

NetFlow (NF) records summarize communication without requiring packet payload content. Common fields include endpoint addresses and ports, protocol information, packet and byte statistics, TCP/IP metadata and flow timing \cite{r17,r19}. The University of Queensland (UQ) NF datasets recast BoT-IoT, CSE-CIC-IDS2018, ToN-IoT and UNSW-NB15 into shared flow representations \cite{r16,r17,r18,uq}. This standardization improves feature-space comparability across benchmark families. The attack schedule, service allocation and traffic composition of each capture can still be reflected in the shared fields.

The CSE-CIC-IDS2018 schedule illustrates the problem. On February 14, 2018, the FTP and SSH brute-force attacks took place in separate intervals, one in the morning and the other in the afternoon \cite{cic2018}. A random split can place flows from each interval in both the training and scoring partitions \cite{hasan}. Even after we remove the endpoint addresses, the start and end times can still locate a flow in the interval assigned to one of the classes. Confusing an FTP attack with an SSH attack affects the recognition of both classes in the multiclass task. In binary classification, both carry the same attack label.

Existing NF studies have examined standardized feature sets, feature importance and the contribution of temporal information \cite{r16,r17,r18,luay26}. A classifier can lose part of its initial score when we remove one group of fields and recover it when we remove another. A comparison between the initial and final representations would miss both changes.

To account for both losses and gains, we examine how the score changes at each stage of the ablation. We address one research question and three subquestions.

\smallskip
\noindent\textit{RQ1.} To what extent does performance on standardized NF benchmarks survive the cumulative removal of service and protocol cues, stack and application metadata, and absolute capture time?

\noindent\textit{RQ1a.} At which adjacent ablation transition do we observe the largest score loss under the defined cumulative removal order?

\noindent\textit{RQ1b.} Are multiclass scores more fragile than binary scores when we consider both the final loss and the losses at intermediate stages?

\noindent\textit{RQ1c.} How do stagewise score traces differ between tree-based and neural models, and across SmallNN, MediumNN, and LargeNN capacities?

\smallskip
We follow each classifier within a dataset release and task from the initial representation (Raw) to the last ablation stage available in its NF generation. We also examine class support and the number of distinct labels represented in the multiclass predictions. Since the retained features also determine which flows the preprocessing procedure treats as duplicates, a score change can reflect a change in the sample as well as a change in the information available to the model.

\section{Recent Work}
\subsection{Benchmark Validity and Generalization in Network Intrusion Detection}
Benchmark criticism in NIDS has moved from general concerns about realism to specific properties of dataset construction and use. Flood et al.\ examined recurrent design problems, including overlap between classes \cite{r01}, and used spectral analysis to characterize the diversity of the inputs \cite{r02}. The survey by Goldschmidt and Chud\'{a} \cite{r03} relates dataset characteristics to their suitability for different research questions. A comparison of three synthetic and two operational datasets also identified differences in the distributions of the flow features \cite{r20}.

These concerns extend the long-standing warning of Sommer and Paxson \cite{r04} about the interpretation of results obtained in a closed experimental setting. Cross-evaluation studies examine how much of the reported performance transfers to another source \cite{r05,r09}, while open-world evaluation also considers incomplete knowledge of the attacks a detector will encounter \cite{r06}. Apruzzese et al.\ \cite{r07} argue that comparisons between algorithms often receive more attention than the conditions under which the reported gains can be used. If performance falls on another network, the class distribution, the collection procedure and the association between a service and an attack may all have changed.

\subsection{Standardized NetFlow Benchmarks and Feature-Space Comparability}
NetFlow v9 and IPFIX specify structured export records and template-defined fields \cite{r26,r27}. The original intrusion detection datasets were collected in different environments and released with different feature vocabularies \cite{r14,cic2018,tonnet,r12}. Sarhan et al.\ \cite{r16,r17,r18} introduced common NF representations and examined how the choice of features affects model performance and generalization. A shared column name can still describe different conditions. A port used by several applications in one network may identify a single service in another.

The third NF generation adds two flow timestamps and eight directional inter-arrival time statistics to the 43 features in v2 \cite{r19,uq}. Luay et al.\ \cite{luay26} examined temporal augmentation in sequence models and separately permuted timestamps, durations and inter-arrival times in the inputs of trained models. Their multiclass results show that these groups differ in their contribution to the reported score. We remove the two timestamps after two preceding ablations and fit each tree ensemble and dense network again. The resulting score describes the classification problem that remains available from an individual flow at that stage.

\subsection{Shortcut Learning, Leakage and Feature Ablation}
A decision rule can perform well under the conditions supplied by a benchmark and fail when those conditions change \cite{r29}. Work on encrypted traffic classification \cite{r08} and on port information in ToN-IoT \cite{r11} illustrates the problem. A destination port may describe a service that is directly relevant to the attack. It may also identify how that service was allocated in the experimental network. Removing the port removes access to both properties.

Preprocessing choices can alter a NIDS task before model training begins. Bouke and Abdullah \cite{r21} study pattern leakage during preprocessing, while Daly Manocchio et al.\ \cite{r22} examine how the choice of preprocessing method affects classification performance. Studies of temporal and spatial bias in malware classification \cite{r24} and of machine learning experiments in security \cite{r25} show why the construction of the partitions also needs to be considered. Hasan \cite{hasan} found that the NTLFlowLyzer exporter recorded absolute timestamps in inter-arrival fields for single-packet directions in four BCCC datasets. In the NF-UNSW-NB15 v3 sample examined in the same study, the timestamps were explicit fields and the author found no corresponding pattern in the inter-arrival statistics. Other associations between the retained fields and the capture schedule remain possible.

In an ablation study, the interpretation of a score change depends on the components removed \cite{r28}. Here, a cue class groups fields that expose a similar kind of information to the model. Features can interact and carry overlapping information \cite{r42}. How much a classifier loses when we remove a group of fields can thus depend on which other fields remain available. We report the full sequence of scores and the change between adjacent stages.

\section{Methodology}
\subsection{Flow Records and Benchmark Corpus}
The benchmark corpus consists of the individual UQ releases of NF-BoT-IoT, NF-CSE-CIC-IDS2018, NF-ToN-IoT and NF-UNSW-NB15 \cite{uq}. We use CICIDS2018 for the CSE-CIC-IDS2018 family, including the v3 file distributed under the shorter name. A release denotes one dataset family in one NF generation. The 12 source files contain 154,917,890 rows, including different representations of related traffic. The number of flows and the proportion of attack traffic vary across releases of the same family.

Each release provides a binary label (\field{Label}) and a multiclass label (\field{Attack}). The binary task separates benign and attack traffic. The multiclass task retains the benign label and distinguishes the attack categories available in the corresponding release. We fitted nine classifiers separately for the two tasks and for each available representation. Table~\ref{tab:design} gives the number of input features and evaluations by NF generation.

\begin{table}[!t]
\caption{Predictors and Evaluations by NF Generation}
\label{tab:design}
\centering\footnotesize\setlength{\tabcolsep}{2pt}\renewcommand{\arraystretch}{1.09}
\begin{tabular*}{\linewidth}{@{\extracolsep{\fill}}lrrrrrrrr@{}}
\toprule
& \multicolumn{5}{c}{Predictors} & \multicolumn{3}{c}{Evaluations} \\
\cmidrule(lr){2-6}\cmidrule(l){7-9}
Generation & Source & Raw & A1 & A2 & A3 & Neural & Trees & Total \\
\midrule
v1 & 12 & 10 & 6 & -- & -- & 96 & 48 & 144 \\
v2 & 43 & 41 & 37 & 25 & -- & 144 & 72 & 216 \\
v3 & 53 & 51 & 47 & 35 & 33 & 192 & 96 & 288 \\
\midrule
Total & & & & & & 432 & 216 & 648 \\
\bottomrule
\end{tabular*}
\tnote{The source width excludes both labels. We removed both IPv4 addresses before fitting the Raw models. A dash denotes an unavailable stage.}
\end{table}

A score trace follows one classifier on one release and one classification task. The $12\times2\times9=216$ traces comprise 648 model evaluations, 324 per task. We summarize the traces by release, task and model family. Each of the resulting 48 profiles contains either three boosted trees or six dense neural networks.

The evaluation inventory identifies the completed comparisons, while the archived benchmark code provides the model settings described below. The available examples cover only a subset of the runs. Separate configuration logs documenting the exact library versions and hardware used for each fit are unavailable.

\subsection{Cumulative Feature Ablation}
We grouped the fields by the information they convey. A field may describe both traffic behavior and benchmark structure. We therefore interpret the change at a transition in relation to the group removed and the features that remain. Appendix~\ref{app:fields} lists the corresponding fields.

\subsubsection{Raw representation}
The three NF generations contain 12, 43 and 53 predictors, respectively \cite{uq}. We excluded both IPv4 addresses from every representation, including Raw. The reference models therefore received 10, 41 and 51 predictors.

\subsubsection{A1. Service and protocol cues}
We removed the source and destination transport ports, the IP protocol number and the application protocol identifier. A1 is the last stage for v1. Its six remaining fields describe bytes and packets in each direction, flow duration and aggregate TCP flags.

\subsubsection{A2. Stack and application metadata}
For v2 and v3, we also removed 12 fields describing time to live, TCP window sizes, directional TCP flags, ICMP types, DNS queries and answers, and FTP return codes. The aggregate field \field{TCP\_FLAGS} remained available.

\subsubsection{A3. Absolute capture time}
For v3, we removed the flow start and end timestamps. Under the v3 schema, the 33 remaining predictors include duration and the minimum, maximum, mean and standard deviation of packet inter-arrival times in each direction \cite{r19}. A3 therefore removes the explicit position of a flow in the capture while retaining information on packet spacing.

\subsection{Data Preparation, Sampling and Partitioning}
At each stage, we separated the labels, selected the predictors and replaced infinite values with missing values. Within each consecutive block of 200,000 source rows, we retained the first occurrence of each distinct vector of predictors. The comparison excluded both labels. Two flows that differ only in their destination ports can therefore remain distinct in Raw and become a single observation in A1. If their labels differ, the first occurrence determines which label remains. Identical records in different blocks can both survive and enter different partitions.

We imputed missing numerical values with column medians estimated before partitioning from up to the first five million source rows. The A1 and A2 fields in Appendix~\ref{app:fields}, when present, and \field{TCP\_FLAGS} retained their numerical scale at this step. For the other numerical fields, including both absolute timestamps when available, we applied $\log(1+\max(x,0))$. We discarded records with unresolved missing predictors.

For each task, we assigned class quotas in proportion to the source label frequencies, rounded to the nearest integer with a minimum of one place per observed class. The target was five million records for BoT-IoT, CICIDS2018 and ToN-IoT in v2 and v3. For the other six releases, the target equaled the number of rows in the source file. We filled the quotas in file order from the surviving records. A class could fall short of its quota, while a class concentrated early in the capture could fill its quota before later flows became eligible.

After dropping classes with fewer than two sampled records, we divided the sample into training and scoring partitions in an 80/20 ratio with seed 42. We stratified by the task label when feasible, with an unstratified random split if stratification failed. We retained classes represented by at least two training examples and one scoring example. For scaling, we used the medians and interquartile ranges of the training partition and stored the inputs in single precision.

All classifiers within a release, task and stage received the same prepared data. Across stages, duplicate removal and sampling followed feature selection. Even with the same split seed, the scoring partitions could therefore differ in their observations and class support. The two tasks also used separate quotas and separately fitted models.

\subsection{Model Families and Evaluation}
\subsubsection{Tree-based classifiers}
We evaluated three implementations of gradient boosting. We used the scikit-learn estimator \field{HistGradientBoostingClassifier} (HGB) \cite{r32,hgb}, LightGBM \cite{r31} and XGBoost \cite{r30}. The maximum depth was 10, the learning rate was 0.1 and the limit was 500 boosting rounds. Binary HGB reserved 10\% of the training data for early stopping with a patience of 15 iterations. Multiclass HGB and LightGBM used no early stopping.

For XGBoost, the binary evaluation metrics were log loss followed by the area under the receiver operating characteristic curve. The multiclass metric was logarithmic loss. The native training interface monitored the scoring partition with a patience of 15 rounds. The prediction call used the full returned ensemble, including any rounds fitted after the best iteration \cite{xgbpredict}.

\subsubsection{Neural networks}
We implemented SmallNN, MediumNN and LargeNN in TensorFlow \cite{r33} and PyTorch \cite{r35}. Their hidden layer widths were $(64,32)$, $(128,64,32)$ and $(256,128,64,32)$, respectively. Each hidden layer used the library's default initialization and a rectified linear activation. The networks also used batch normalization \cite{r34} and dropout \cite{r36}. In our implementation, batch normalization followed the activation and preceded dropout in layers with at least 64 units. At 32 units, dropout followed the activation directly. The dropout rates were 0.4 at 256 units, 0.3 at 128 and 64 units, and 0.2 at 32 units.

TensorFlow used Adam with its default learning rate and binary or sparse categorical cross-entropy. PyTorch used AdamW with an initial learning rate of 0.001 and zero weight decay. Its loss functions were binary cross-entropy with logits and multiclass cross-entropy. Both implementations used unweighted losses, batches of 1,024 examples and up to 20 epochs. Both reshuffled training examples between epochs. TensorFlow used a shuffle buffer of 10,000 examples.

We selected network weights by loss on the scoring partition, with a patience of 15 epochs. TensorFlow multiplied the learning rate by 0.2 after three epochs without improvement, down to $10^{-6}$. The benchmark used a single seed setting (42) without enforcing deterministic operations across libraries.

\subsubsection{Scoring}
For binary classification, the TensorFlow implementation assigned the attack label when the sigmoid probability was at least 0.5. The PyTorch scorer compared the output logit directly with 0.5, assigning the attack label at or above this value. This corresponds to a probability threshold of approximately 0.6225. We retain the scores at these different operating points. For multiclass classification, both implementations selected the class with the highest output.

The scoring partition supplied the reported scores and informed early stopping for the neural networks and XGBoost. We consequently interpret the scores as exploratory within-release results. Estimating generalization after model selection requires an independent test partition.

\subsection{Score-Trace Measures}
For binary classification we use $F_1$ for the attack class. For multiclass classification we average class-specific $F_1$ over the union of observed and predicted labels, including benign traffic \cite{r39,r40}. Undefined ratios contribute zero. We also examine the Matthews correlation coefficient (MCC) for one binary comparison because it incorporates true negatives \cite{r37}.

Let $q_{is}$ denote the score of trace $i$ at stage $s$, with Raw indexed by zero and the deepest available stage denoted by $m_i$. The adjacent drop $d_{is}$ and the net signed drop $N_i$ are
\begin{equation}
d_{is}=q_{i,s-1}-q_{is},\qquad N_i=q_{i0}-q_{i m_i}.
\label{eq:drop}
\end{equation}
A positive value denotes a decline. The Fragility Index $\mathrm{FI}_i$ records the positive loss that remains at the final stage. Positive Ablation Burden $L_i$ accumulates the losses at all transitions,
\begin{equation}
\mathrm{FI}_i=\max(N_i,0),\qquad
L_i=\sum_{s=1}^{m_i}\max(d_{is},0).
\label{eq:loss}
\end{equation}
We refer to $L_i$ as cumulative loss. A gain at A2 can offset a loss at A1 in the net comparison. The cumulative loss retains the decline observed at A1.

We compute each change within a classifier trace before taking the median across classifiers in a profile. Since classifiers can change rank between stages, subtracting two stage medians can give a different result. For each task, we summarize the 24 profile medians with equal weight for each release and model family. We pair the two tasks by release and model family, giving each pair the same number of transitions. Comparisons across tasks reflect both the classification problem and the averaging rule used to score it. The 648 evaluations share models and source data and are not independent replications.

We also count profiles in which a median decline is followed by a median gain at any later transition. We repeat the count requiring both magnitudes to exceed 0.005. Different classifiers may account for the two median changes. Appendix~\ref{app:fields} describes the separate grouping of profiles by the relative sizes of declines and gains.

\subsection{Class Coverage in Multiclass Classification}
For each final multiclass evaluation, we count the observed labels $K$ and the predicted labels $P$ from the nonempty rows and columns of the confusion matrix. When $P<K$, at least $K-P$ observed classes receive no predictions. A model can predict every class at least once and still misclassify most flows in a particular class. We therefore read the shortfall $\max(K-P,0)$ together with minimum class support and \macro{}.

\section{Results}\label{sec:results}
\subsection{Score Retention in Binary and Multiclass Classification}
\begin{figure*}[!p]
\centering
\includegraphics[width=1.0\linewidth]{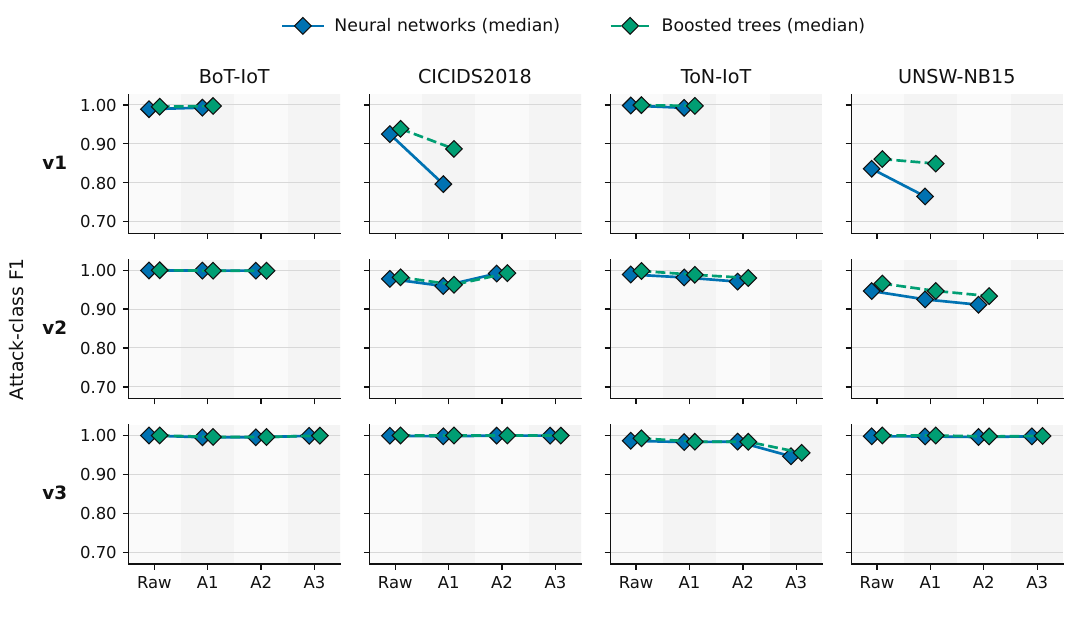}
\caption{Binary classification across the ablation stages. Each diamond gives the median attack-class \F{} of six neural networks or three boosted trees. The first generation ends at A1 and the second at A2. The vertical axis starts above zero to show changes in the binary scores.}\label{fig:binary}
\end{figure*}

\begin{figure*}[!p]
\centering
\includegraphics[width=1.0\linewidth]{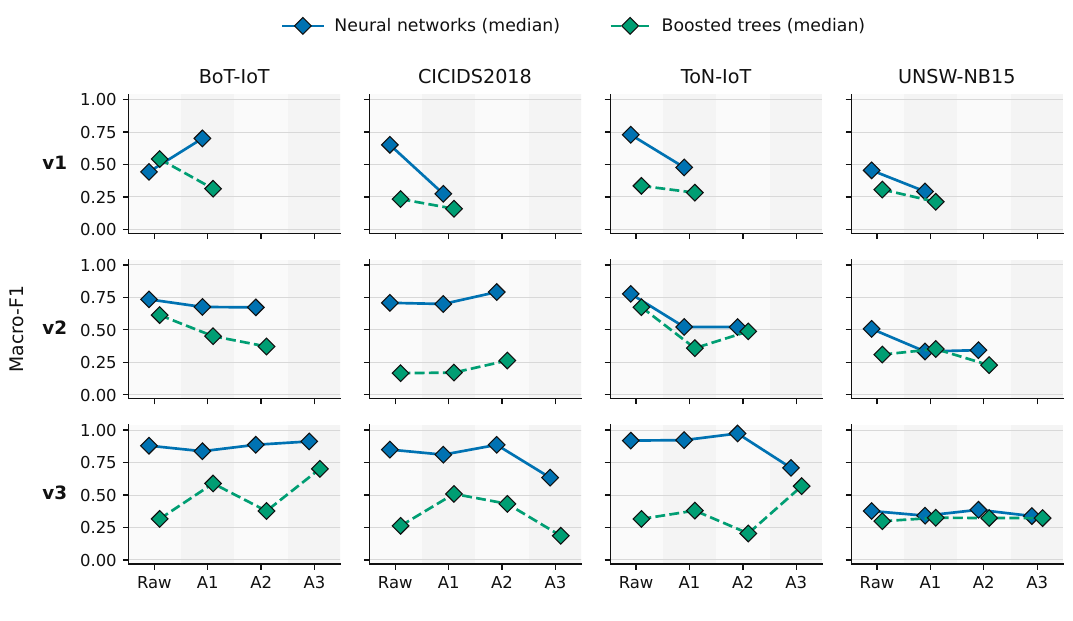}
\caption{Multiclass classification across the same ablation stages. Diamonds give the median \macro{} for each model family. Different classifiers can occupy the middle ranks at successive stages. Only v3 includes the removal of absolute timestamps at A3.}\label{fig:v3}
\end{figure*}

Across the 24 profiles per task, median attack-class \F{} changed from 0.9940 in Raw to 0.9924 at the deepest available stage. Median multiclass \macro{} changed from 0.4809 to 0.3569. Figs.~\ref{fig:binary} and~\ref{fig:v3} show the two tasks by dataset and NF generation. Table~\ref{tab:summary} reports the corresponding results by generation. Tables~\ref{tab:binary} and~\ref{tab:multi} in Appendix~\ref{sec:profiles} give the score traces summarized by model family.

\begin{table}[!t]
\caption{Median Scores and Losses by NF Generation}
\label{tab:summary}
\centering\footnotesize\setlength{\tabcolsep}{2.6pt}\renewcommand{\arraystretch}{1.09}
\begin{tabular*}{\linewidth}{@{\extracolsep{\fill}}llrrrr@{}}
\toprule
NF & Task & Raw & Final & Net drop & Cum. loss \\
\midrule
v1 & Binary & 0.9638 & 0.9397 & $0.0088$ & 0.0088 \\
v1 & Multiclass & 0.4491 & 0.2875 & $0.1554$ & 0.1554 \\
\addlinespace[3pt]
v2 & Binary & 0.9853 & 0.9857 & $0.0094$ & 0.0182 \\
v2 & Multiclass & 0.6436 & 0.4293 & $0.1097$ & 0.1605 \\
\addlinespace[3pt]
v3 & Binary & 0.9996 & 0.9989 & $0.0007$ & 0.0032 \\
v3 & Multiclass & 0.3468 & 0.6015 & $0.0102$ & 0.1269 \\
\bottomrule
\end{tabular*}
\tnote{Each entry is the median of eight profile medians. The final stage is A1 in v1, A2 in v2 and A3 in v3. In v3, the multiclass loss exceeded the binary loss in four of eight pairs for net drop and in all eight for cumulative loss.}
\end{table}

\begin{figure*}[!t]
\centering
\includegraphics[width=1.0\linewidth]{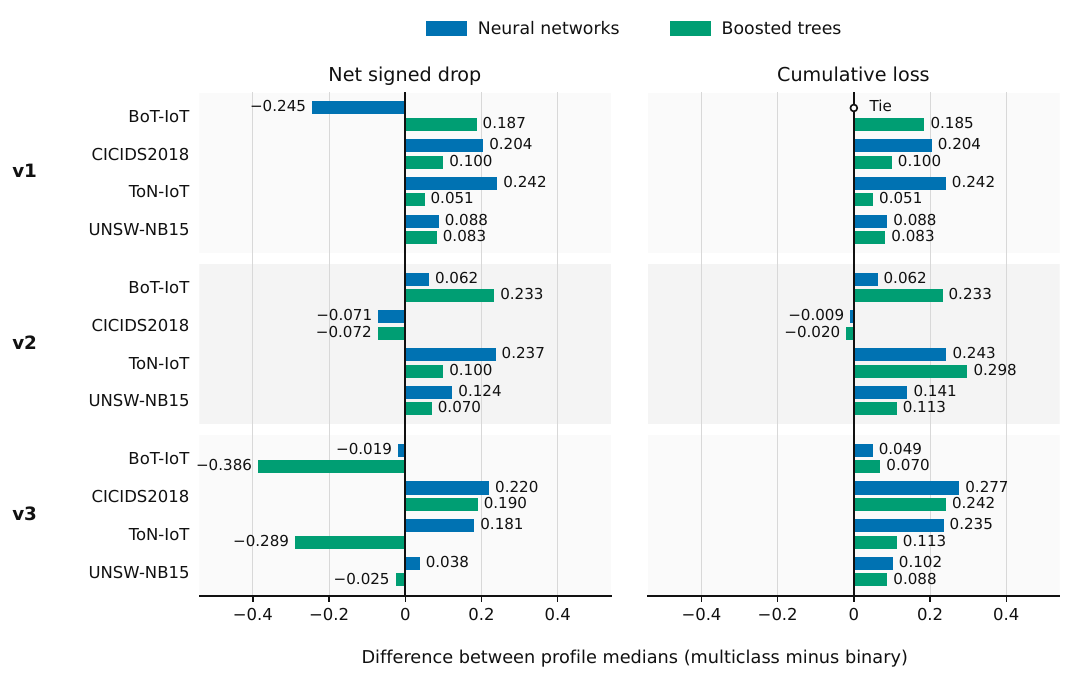}
\caption{Difference between multiclass and binary profile medians for the net signed drop (left) and cumulative loss (right). Bars to the right of zero indicate a larger net drop or cumulative loss for multiclass classification. Each pair of bars shows neural networks above boosted trees. The open circle marks a tie.}\label{fig:loss}
\end{figure*}

The median net signed drop was 0.0015 for binary classification and 0.1097 for multiclass classification. When we retained the losses at all intermediate stages, the median cumulative loss was 0.0088 and 0.1503, respectively. Multiclass loss exceeded binary loss in 17 of the 24 comparisons by net drop and in 21 by cumulative loss (Fig.~\ref{fig:loss}). In the latter comparison, the two BoT-IoT v1 neural profiles had zero median loss. Replacing the median within each profile with the arithmetic mean gave 22 larger multiclass losses and one tie.

The difference between the two measures was most apparent in v3. In all eight release and model family pairs, multiclass classification had the larger cumulative loss. Only four of the same eight pairs had a larger multiclass net drop (Tables~\ref{tab:binary} and~\ref{tab:multi}). On BoT-IoT v3, the neural networks lost a median of 0.0405 in \macro{} at A1, followed by median gains at both A2 and A3. The median net drop was $-0.0177$. Across all releases, eight profiles had a median Fragility Index of zero and a positive median cumulative loss.

Both comparisons in which binary cumulative loss exceeded multiclass cumulative loss occurred on CICIDS2018 v2. At A1, the median binary losses were 0.0184 for the networks and 0.0196 for the trees. By A2, both families had exceeded their median Raw scores. The trees had zero median multiclass cumulative loss, although their median \macro{} was only 0.1657 in Raw and 0.2631 at A2.

For the six neural networks on BoT-IoT v1, median attack-class \F{} increased from 0.9890 in Raw to 0.9929 at A1. Over the same transition, median MCC increased from 0.3990 to 0.9055. All six networks obtained a higher MCC at A1.

\subsection{Service and Protocol Cues}
The largest median loss in \macro{} at A1 occurred on CICIDS2018 v1. All six neural networks obtained lower scores, with individual losses between 0.2725 and 0.4016 and a median of 0.3320. In both implementations, SmallNN obtained a higher final score than MediumNN and LargeNN. On ToN-IoT, the median neural loss at A1 was 0.2474 in v1 and 0.2529 in v2. In v3, where the flow timestamps were available at A1, it was 0.0095.

In 19 of the 32 profiles with at least two transitions, a median decline preceded a median gain. In 11 profiles, both changes exceeded 0.005 in magnitude. The trees on ToN-IoT v2 lost a median of 0.3159 in \macro{} at A1 and gained 0.1237 at A2. Even within the same model family, the final losses varied. On BoT-IoT v2, HGB declined from 0.6130 to 0.1584, while XGBoost declined from 0.9672 to 0.8361. These were the largest and smallest net drops among the three trees for this release.

Under the descriptive rule in Appendix~\ref{app:fields}, 11 of the 48 profiles showed little movement, all of them binary. Two showed gains with little or no loss, and six combined gains and losses of comparable size. Of the 29 remaining profiles, 20 had their largest median drop at A1, three at A2 and six at A3. Twelve of the 20 profiles assigned to A1 came from v1, where A1 was the only possible transition. In v3, the rule assigned no profile to A1. Four multiclass and two binary profiles were assigned to A3.

\subsection{Absolute Capture Time}
The median neural \macro{} reached its highest value at A2 on three of the four v3 datasets (Fig.~\ref{fig:v3}). On ToN-IoT, it declined from 0.9744 to 0.7095 after timestamp removal. On CICIDS2018, it declined from 0.8869 to 0.6343, and on UNSW-NB15 from 0.3866 to 0.3384. All six networks obtained lower scores on each of these datasets. The median within-classifier drops were 0.2653, 0.2545 and 0.0488, respectively (Table~\ref{tab:time}). For binary classification, the corresponding median drops on ToN-IoT and CICIDS2018 were 0.0378 and 0.0001.

\begin{table}[!t]
\caption{Multiclass \macro{} Before and After Timestamp Removal in v3}
\label{tab:time}
\centering\footnotesize\setlength{\tabcolsep}{2.6pt}\renewcommand{\arraystretch}{1.09}
\begin{tabular*}{\linewidth}{@{\extracolsep{\fill}}llrrrr@{}}
\toprule
Dataset & Family & A2 & A3 & Drop & Lower \\
\midrule
BoT-IoT & Neural & 0.8875 & 0.9132 & $-0.0249$ & 2/6 \\
 & Trees & 0.3773 & 0.7021 & $-0.3145$ & 0/3 \\
\addlinespace[3pt]
CICIDS2018 & Neural & 0.8869 & 0.6343 & $0.2545$ & 6/6 \\
 & Trees & 0.4324 & 0.1862 & $0.2420$ & 2/3 \\
\addlinespace[3pt]
ToN-IoT & Neural & 0.9744 & 0.7095 & $0.2653$ & 6/6 \\
 & Trees & 0.2043 & 0.5686 & $-0.3643$ & 1/3 \\
\addlinespace[3pt]
UNSW-NB15 & Neural & 0.3866 & 0.3384 & $0.0488$ & 6/6 \\
 & Trees & 0.3230 & 0.3225 & $0.0901$ & 2/3 \\
\bottomrule
\end{tabular*}
\tnote{A2 and A3 give the stage medians. Drop gives the median of the individual differences, A2 minus A3. Lower counts the classifiers that obtained a lower score at A3.}
\end{table}

On ToN-IoT v3, two of the three trees improved at A3. The median tree score increased from 0.2043 to 0.5686 and remained below the neural median of 0.7095. On CICIDS2018 v3, two trees declined. BoT-IoT was the only v3 dataset for which both model families obtained higher median \macro{} after timestamp removal.

On UNSW-NB15 v3, the median tree score changed from 0.3230 to 0.3225. Two of the three trees obtained lower scores, and the median of the three individual drops was 0.0901. Subtracting the stage medians would give a decline of only 0.0005.

\subsection{Model Family and Neural Network Capacity}
XGBoost obtained the highest final \macro{} of the nine classifiers in 11 of the 12 releases. The exception was CICIDS2018 v3, where TensorFlow LargeNN obtained 0.6577 and XGBoost obtained 0.6525. On the same release, HGB and LightGBM obtained 0.0724 and 0.1862, respectively. The median of the three trees was therefore 0.1862, although one of them came close to the highest neural score. Table~\ref{tab:models} summarizes the results for each classifier across releases.

\begin{table}[!t]
\caption{Multiclass Results by Classifier}
\label{tab:models}
\centering\footnotesize\setlength{\tabcolsep}{1.5pt}\renewcommand{\arraystretch}{1.09}
\begin{tabular*}{\linewidth}{@{\extracolsep{\fill}}lrrrrr@{}}
\toprule
Classifier & Raw & Final & Net & Cum. & Fewer \\
\midrule
TensorFlow Small & 0.704 & 0.574 & $0.109$ & 0.109 & 11 \\
TensorFlow Medium & 0.718 & 0.580 & $0.175$ & 0.175 & 11 \\
TensorFlow Large & 0.717 & 0.626 & $0.151$ & 0.196 & 10 \\
\addlinespace[3pt]
PyTorch Small & 0.714 & 0.571 & $0.154$ & 0.159 & 10 \\
PyTorch Medium & 0.718 & 0.567 & $0.163$ & 0.167 & 10 \\
PyTorch Large & 0.713 & 0.613 & $0.162$ & 0.168 & 10 \\
\addlinespace[3pt]
HistGradientBoosting & 0.248 & 0.228 & $0.064$ & 0.148 & 3 \\
LightGBM & 0.307 & 0.298 & $0.013$ & 0.091 & 1 \\
XGBoost & 0.847 & 0.736 & $0.133$ & 0.133 & 2 \\
\bottomrule
\end{tabular*}
\tnote{Scores, net drops and cumulative losses are medians over 12 releases. Fewer counts releases in which the classifier predicted fewer distinct labels than appeared in the final scoring partition.}
\end{table}

For each release, we compared network sizes separately within TensorFlow and PyTorch. LargeNN obtained a higher final \macro{} than SmallNN in 20 of the 24 comparisons. The median signed difference, LargeNN minus SmallNN, was 0.0177 across all 24 comparisons. Scores increased at both steps from SmallNN to MediumNN to LargeNN in 12 cases. LargeNN ranked first among the three sizes in 15 cases, MediumNN in seven and SmallNN in two. Both SmallNN wins occurred on CICIDS2018 v1.

\subsection{Class Support and Multiclass Performance}
The number of classes available for evaluation sometimes differed from the number of labels in the source file (Table~\ref{tab:release}). On CICIDS2018 v1, the scoring partition contained 12 of the 15 source labels. The six neural networks predicted between four and six distinct labels each. On ToN-IoT v1, the scoring partition contained eight of the ten source labels. A class absent from both observations and predictions drops out of \macro{}. An observed class with no predictions contributes zero.

\begin{table*}[!t]
\caption{Source Files and Final Multiclass Scoring Partitions}
\label{tab:release}
\centering\footnotesize\setlength{\tabcolsep}{2.6pt}\renewcommand{\arraystretch}{1.09}
\begin{tabular*}{\linewidth}{@{\extracolsep{\fill}}lrrrrrrr@{}}
\toprule
& \multicolumn{3}{c}{Source file} & \multicolumn{4}{c}{Final scoring partition} \\
\cmidrule(lr){2-4}\cmidrule(l){5-8}
Release & Rows & Attack (\%) & Labels & Rows & Labels & Min. & Fewer \\
\midrule
BoT-IoT v1 & 600,100 & 97.69 & 5 & 8,208 & 5 & 3 & 6 \\
CICIDS2018 v1 & 8,392,401 & 12.14 & 15 & 553,670 & 12 & 6 & 9 \\
ToN-IoT v1 & 1,379,274 & 80.40 & 10 & 88,713 & 8 & 7 & 7 \\
UNSW-NB15 v1 & 1,623,118 & 4.46 & 10 & 76,089 & 10 & 26 & 6 \\
\addlinespace[3pt]
BoT-IoT v2 & 37,763,497 & 99.64 & 5 & 562,980 & 5 & 64 & 6 \\
CICIDS2018 v2 & 18,893,708 & 11.95 & 15 & 632,561 & 15 & 23 & 3 \\
ToN-IoT v2 & 16,940,496 & 63.99 & 10 & 274,851 & 10 & 21 & 6 \\
UNSW-NB15 v2 & 2,390,275 & 3.98 & 10 & 27,853 & 10 & 20 & 6 \\
\addlinespace[3pt]
BoT-IoT v3 & 16,933,808 & 99.69 & 5 & 133,088 & 5 & 89 & 0 \\
CICIDS2018 v3 & 20,115,529 & 12.93 & 15 & 963,558 & 15 & 1 & 8 \\
ToN-IoT v3 & 27,520,260 & 38.98 & 10 & 501,287 & 10 & 144 & 5 \\
UNSW-NB15 v3 & 2,365,424 & 5.40 & 10 & 248,607 & 10 & 30 & 6 \\
\bottomrule
\end{tabular*}
\tnote{Source counts come from the study inventory. Source labels are distinct values of \field{Attack}, including benign traffic. The BoT-IoT v3 row count agrees with the class totals in \cite{r19}. Min. gives the smallest observed class count. We recovered partition sizes by dividing this count by its unrounded share and rounding to the nearest integer. All nine classifiers gave the same partition sizes within a release. Fewer counts classifiers with fewer predicted than observed labels.}
\end{table*}

\begin{figure*}[!t]
\centering
\includegraphics[width=1.0\linewidth]{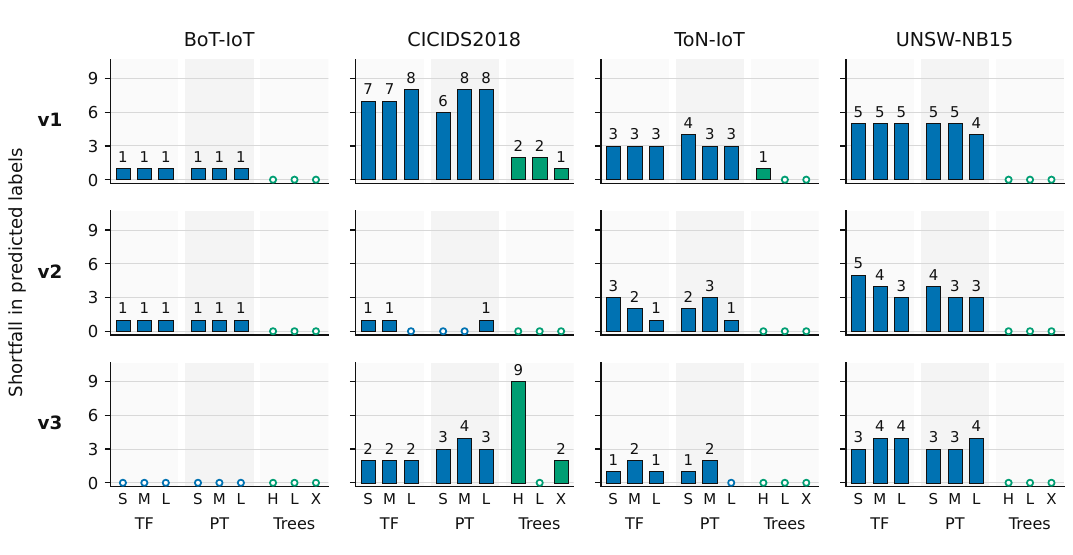}
\caption{Shortfall in predicted labels at the final multiclass stage, $\max(K-P,0)$. Open circles denote zero. For TensorFlow (TF) and PyTorch (PT), S, M and L denote SmallNN, MediumNN and LargeNN. The three trees are HGB (H), LightGBM (L) and XGBoost (X). Table~\ref{tab:release} gives the observed label counts.}\label{fig:coverage}
\end{figure*}

In 62 of 72 final neural evaluations and six of 36 final tree evaluations, the classifiers predicted fewer distinct labels than were observed (Fig.~\ref{fig:coverage}). On CICIDS2018 v3, a single flow represented the least frequent class. On ToN-IoT v3, the minimum class support was 144, yet five of the six networks predicted fewer than ten labels.

All three trees predicted the five classes in BoT-IoT v2. Their final \macro{} ranged from 0.1584 to 0.8361. Each of the six neural networks predicted four classes and obtained a score between 0.6702 and 0.6733. Only XGBoost exceeded the neural scores.

\section{Discussion and Limitations}

\subsection{Service Information and the Attack Schedule}
Had we stopped at A2 on CICIDS2018 v3, we could have argued that the neural networks had little use for the ports and protocol identifiers. Their median \macro{} was higher than in Raw. At that stage, however, the networks still had another way of identifying the service under attack.

Consider again the FTP and SSH brute-force attacks in CSE-CIC-IDS2018. The service is part of the class label. We have good reason to expect the destination port to help us separate the two attacks. We have little reason to expect an FTP brute-force attack to take place in the morning. Yet, given the schedule of February 14, 2018 \cite{cic2018}, the time of capture could separate the two groups of malicious flows. Either field could help a classifier name the attack even if it had difficulty separating an attempted intrusion from legitimate use of the same service.

Although the aggregate scores do not tell us how often the networks confused these two classes, the decline in \macro{} extended to all six networks when we removed the timestamps. Flow duration and packet spacing were still available. The capture schedule may have allowed them to recover some of the information lost at A1. If so, restoring the four A1 fields should reduce the loss associated with timestamp removal. We could examine this possible interaction \cite{r42} by comparing the scores with and without timestamps on the same v3 flows, first with the service fields available and then without them.

The frequency with which A1 accounted for the largest loss (RQ1a) partly reflects the design of the NF datasets. More than half of the profiles assigned to A1 came from v1, where it was the only possible transition. In v3, the rule in Appendix~\ref{app:fields} assigned none to A1. Because traffic composition also varies across generations, we cannot attribute this change to the additional fields in v3 alone.

On BoT-IoT, Luay et al.\ \cite{luay26} found that shuffling the timestamps reduced the multiclass performance of their trained sequence models. Both model families in our study obtained higher median scores after timestamp removal. A classifier may rely on the time of capture even when the remaining fields would suffice to separate the attacks. Permutation tests that reliance in the trained model, while refitting allows the classifier to learn from the remaining fields. Since the studies also differ in model architecture and input representation, a direct comparison would require applying both procedures to the same classifiers and flows.

\subsection{What Survives Feature Removal?}
On BoT-IoT v1, we can obtain an attack-class \F{} of 0.9883 without recognizing a single benign flow. At an attack proportion $p$, assigning the attack label to every flow gives $\F=2p/(1+p)$. The calculation uses the source prevalence, which can change after duplicate removal and sampling.

On the records we scored, the small change in attack-class \F{} concealed how much more closely the neural predictions agreed with the labels after A1. The improvement was apparent in MCC, which also takes true negatives into account \cite{r37}. To estimate how many false alerts an analyst would have to examine, we would need the false positive rate at the selected operating point and the volume of benign traffic on the network \cite{r38}.

In the multiclass task, ranking classifiers by the smallest median net drop would place LightGBM first (Table~\ref{tab:models}). XGBoost lost more, yet its median \macro{} after the last ablation was higher than the median LightGBM obtained in Raw. The lower the initial score, the less a classifier can lose.

How often multiclass losses exceed binary losses (RQ1b) depends in part on what we count as recovery. A classifier can regain its initial \macro{} by improving on one attack while continuing to misclassify another. The score trace tells us when performance declined. To establish whether the same attacks accounted for the loss and the subsequent gain, we would need the class-specific scores at each stage.

\subsection{Model Choice and Class Coverage}
The number of distinct labels predicted at the final stage places an upper bound on the score. If $P<K$, at most $P$ class-specific scores can be positive and \macro{} cannot exceed $P/K$. On CICIDS2018 v1, PyTorch SmallNN predicted only six labels for the twelve observed classes. This placed an upper bound of 0.5 on its \macro{}, which reached 0.3490. Conversely, on BoT-IoT v2, choosing either HGB or LightGBM over a neural network would have given us predictions for one additional class at the expense of a lower \macro{}. Whether that trade-off is acceptable depends on which class the network omitted and how often the tree correctly identified it.

Class imbalance may contribute to the omission of a class \cite{r40}. On CICIDS2018 v3, the recall of the least frequent class depends on the classification of a single flow. On ToN-IoT v3, even the least frequent class had 144 observations in the scoring partition, yet five of the six networks failed to predict at least one class. Increasing network capacity often improved \macro{} (RQ1c), but LargeNN still predicted fewer labels than were observed on ten of the twelve releases in each implementation (Table~\ref{tab:models}). For an analyst interested in a particular attack, the choice between SmallNN and LargeNN would require the class-specific results.

A tree can separate capture intervals by splitting on timestamp thresholds \cite{r41,r30,r31}. On ToN-IoT v3, two of the three trees improved when we removed the timestamps, while all six networks lost performance. Within each stage, the nine classifiers received the same flows. Any explanation based on a change in sample composition would also have to account for the opposite responses to that change.

\subsection{Limitations}
Our treatment of duplicate flows can conceal some of the errors introduced by feature removal. Consider two flows with different attack labels that become identical after we remove the destination port. If we scored both flows, a deterministic classifier receiving one flow at a time would have to misclassify at least one of them. If they occur in the same block, our procedure retains only the first. We can therefore discard the very observation that would have revealed the ambiguity. Conversely, removing repeated examples of an easily recognized attack can leave a more difficult sample. The class quotas and the order in which we fill them further affect which flows enter the scoring partition.

To separate these effects, we would select the flows and assign them to partitions before ablation, retain records that become identical and report how often their labels disagree. The available summaries lack the row assignments and intermediate class counts needed to reconstruct this comparison. Some attacks may also require a sequence of flows or information about the host that no individual NF record provides.

Imputation used information from the source file before partitioning. The scoring partition informed neural model selection and early stopping for XGBoost. We cannot estimate the resulting bias in the adjacent differences. The two neural implementations also used different binary operating points, and a single seed setting gives us no estimate of variation across fits.

The four benchmark families share NF extraction conventions and each evaluation draws its training and scoring records from the same release. Transfer to another network or to previously unseen attacks poses a separate evaluation problem \cite{r04,r05,r06}.

\begin{table*}[!t]
\caption{Additional Fields Removed at Each Ablation Stage}
\label{tab:fields}
\centering\footnotesize\setlength{\tabcolsep}{2.6pt}\renewcommand{\arraystretch}{1.09}
\begin{tabular*}{\linewidth}{@{\extracolsep{\fill}}llp{.715\linewidth}@{}}
\toprule
Stage & Information & Field names \\
\midrule
A1 & Ports & \field{L4\_SRC\_PORT}, \field{L4\_DST\_PORT}\\
& Protocols & \field{PROTOCOL}, \field{L7\_PROTO}\\
\addlinespace
A2 & Time to live & \field{MIN\_TTL}, \field{MAX\_TTL}\\
& TCP windows & \field{TCP\_WIN\_MAX\_IN}, \field{TCP\_WIN\_MAX\_OUT}\\
& Directional flags & \field{CLIENT\_TCP\_FLAGS}, \field{SERVER\_TCP\_FLAGS}\\
& ICMP & \field{ICMP\_TYPE}, \field{ICMP\_IPV4\_TYPE}\\
& DNS & \field{DNS\_QUERY\_ID}, \field{DNS\_QUERY\_TYPE}, \field{DNS\_TTL\_ANSWER}\\
& FTP & \field{FTP\_COMMAND\_RET\_CODE}\\
\addlinespace
A3 & Clock time & \field{FLOW\_START\_MILLISECONDS}, \field{FLOW\_END\_MILLISECONDS}\\
\bottomrule
\end{tabular*}
\end{table*}

\section{Conclusion}
Most of the binary attack-class \F{} survived the cumulative removal of the NF fields we examined. For attack identification, the apparent stability of a classifier depended on where we ended the evaluation and on whether we allowed subsequent gains to offset earlier losses.

For flow-based NIDS, we see little reason to discard a field simply because it helps identify an attack in a benchmark. The service under attack may be part of what we want the classifier to recognize. For CICIDS2018, we would retain the service information and examine whether the classifier can still separate FTP and SSH brute-force attacks when their schedules overlap. We would also ask how well it distinguishes each attack from benign traffic on the same service.

\section*{Data and Code Availability}
The UQ datasets are publicly available \cite{uq}. The accompanying analysis archive contains the evaluation inventory, 48 profiles, 108 multiclass traces with final class counts, timestamp comparisons and the BoT-IoT binary example. Its Python script regenerates the four figures and the numerical results in Tables~\ref{tab:summary}--\ref{tab:release}, \ref{tab:binary} and~\ref{tab:multi}. The summaries omit per-flow predictions and partition assignments, precluding independent recalculation of every score.

\section*{Acknowledgment}
We used OpenAI's ChatGPT to assist with drafting and revising the manuscript, comparing the recorded results with the benchmark code, checking references, and preparing the analysis script and figures.

\appendices
\section{Feature Groups and Profile Classification}\label{app:fields}
Table~\ref{tab:fields} gives the cumulative exclusions. We excluded \field{IPV4\_SRC\_ADDR} and \field{IPV4\_DST\_ADDR} at every stage. Both \field{Label} and \field{Attack} were reserved for the classification tasks.

Let $d_s$ denote the median within-classifier drop at transition $s$ for one profile. We sum declines $D=\sum_s\max(d_s,0)$ and gains $G=\sum_s\max(-d_s,0)$. Here we take the median before summing. In (\ref{eq:loss}) we sum each classifier's losses before taking the median. These quantities need not agree.

The descriptive tolerance $\epsilon$ was the larger of 0.005 and the tenth percentile of the 96 absolute median changes (0.000203). We grouped profiles with $D,G\leq\epsilon$ as small changes and those with $D\leq\epsilon<G$ as gains. When both sums exceeded $\epsilon$ and $\min(D,G)/\max(D,G)\geq0.35$, we classified the profile as mixed. We assigned each remaining profile to the stage with the largest positive median drop.

Varying $\epsilon$ over 0.0025, 0.005 and 0.010 and the ratio threshold over 0.25, 0.35 and 0.50 gave 18--22 assignments to A1, three or four to A2 and five or six to A3. Between eight and twelve profiles fell into the small-change group. The task comparisons use the continuous scores and are independent of these thresholds.

\section{Scores for the 48 Profiles}\label{sec:profiles}
Tables~\ref{tab:binary} and~\ref{tab:multi} summarize six networks or three trees per row. The first four numerical columns contain median scores. The remaining columns give medians of changes calculated within classifiers using (\ref{eq:drop}) and (\ref{eq:loss}). A dash denotes an unavailable stage. Positive $d_s$ and $N$ denote declines. A printed zero can include a nonzero change smaller than 0.00005 in absolute value.

\IEEEtriggeratref{35}
\bibliographystyle{IEEEtran}
\bibliography{references}

\begin{table*}[!p]
\caption{Binary Classification. Scores Refer to Attack-Class \F{}}
\label{tab:binary}
\centering\footnotesize\setlength{\tabcolsep}{3pt}\renewcommand{\arraystretch}{1.11}
\begin{tabular*}{\linewidth}{@{\extracolsep{\fill}}llrrrrrrrrr@{}}
\toprule
 & & \multicolumn{4}{c}{Median score} & \multicolumn{3}{c}{Adjacent drop} & \multicolumn{2}{c}{Losses} \\
\cmidrule(lr){3-6}\cmidrule(lr){7-9}\cmidrule(l){10-11}
Release & Family & Raw & A1 & A2 & A3 & $d_1$ & $d_2$ & $d_3$ & $N$ & $L$ \\
\midrule
BoT-IoT v1 & Neural & 0.9890 & 0.9929 & \textemdash & \textemdash & $-0.0028$ & \textemdash & \textemdash & $-0.0028$ & 0.0000 \\
 & Trees & 0.9954 & 0.9972 & \textemdash & \textemdash & $-0.0019$ & \textemdash & \textemdash & $-0.0019$ & 0.0000 \\
\addlinespace[1.9pt]
CICIDS2018 v1 & Neural & 0.9248 & 0.7964 & \textemdash & \textemdash & $0.1275$ & \textemdash & \textemdash & $0.1275$ & 0.1275 \\
 & Trees & 0.9385 & 0.8869 & \textemdash & \textemdash & $0.0513$ & \textemdash & \textemdash & $0.0513$ & 0.0513 \\
\addlinespace[1.9pt]
ToN-IoT v1 & Neural & 0.9983 & 0.9924 & \textemdash & \textemdash & $0.0059$ & \textemdash & \textemdash & $0.0059$ & 0.0059 \\
 & Trees & 0.9994 & 0.9974 & \textemdash & \textemdash & $0.0018$ & \textemdash & \textemdash & $0.0018$ & 0.0018 \\
\addlinespace[1.9pt]
UNSW-NB15 v1 & Neural & 0.8358 & 0.7647 & \textemdash & \textemdash & $0.0722$ & \textemdash & \textemdash & $0.0722$ & 0.0722 \\
 & Trees & 0.8608 & 0.8491 & \textemdash & \textemdash & $0.0117$ & \textemdash & \textemdash & $0.0117$ & 0.0117 \\
\addlinespace[1.9pt]
BoT-IoT v2 & Neural & 0.9994 & 0.9989 & 0.9988 & \textemdash & $0.0005$ & $0.0001$ & \textemdash & $0.0006$ & 0.0006 \\
 & Trees & 0.9998 & 0.9987 & 0.9985 & \textemdash & $0.0011$ & $0.0001$ & \textemdash & $0.0008$ & 0.0014 \\
\addlinespace[1.9pt]
CICIDS2018 v2 & Neural & 0.9776 & 0.9593 & 0.9914 & \textemdash & $0.0184$ & $-0.0320$ & \textemdash & $-0.0134$ & 0.0184 \\
 & Trees & 0.9818 & 0.9626 & 0.9923 & \textemdash & $0.0196$ & $-0.0302$ & \textemdash & $-0.0106$ & 0.0196 \\
\addlinespace[1.9pt]
ToN-IoT v2 & Neural & 0.9889 & 0.9813 & 0.9707 & \textemdash & $0.0070$ & $0.0113$ & \textemdash & $0.0180$ & 0.0180 \\
 & Trees & 0.9979 & 0.9882 & 0.9800 & \textemdash & $0.0097$ & $0.0079$ & \textemdash & $0.0179$ & 0.0179 \\
\addlinespace[1.9pt]
UNSW-NB15 v2 & Neural & 0.9464 & 0.9249 & 0.9113 & \textemdash & $0.0211$ & $0.0143$ & \textemdash & $0.0354$ & 0.0354 \\
 & Trees & 0.9657 & 0.9466 & 0.9335 & \textemdash & $0.0190$ & $0.0130$ & \textemdash & $0.0323$ & 0.0323 \\
\addlinespace[1.9pt]
BoT-IoT v3 & Neural & 1.0000 & 0.9953 & 0.9953 & 0.9991 & $0.0047$ & $0.0000$ & $-0.0037$ & $0.0009$ & 0.0047 \\
 & Trees & 1.0000 & 0.9962 & 0.9961 & 0.9995 & $0.0038$ & $0.0000$ & $-0.0034$ & $0.0005$ & 0.0040 \\
\addlinespace[1.9pt]
CICIDS2018 v3 & Neural & 0.9993 & 0.9979 & 0.9996 & 0.9995 & $0.0015$ & $-0.0018$ & $0.0001$ & $-0.0002$ & 0.0016 \\
 & Trees & 1.0000 & 0.9999 & 0.9999 & 0.9997 & $0.0001$ & $-0.0001$ & $0.0002$ & $0.0003$ & 0.0003 \\
\addlinespace[1.9pt]
ToN-IoT v3 & Neural & 0.9864 & 0.9830 & 0.9842 & 0.9464 & $0.0036$ & $-0.0010$ & $0.0378$ & $0.0394$ & 0.0406 \\
 & Trees & 0.9926 & 0.9840 & 0.9837 & 0.9554 & $0.0089$ & $0.0002$ & $0.0280$ & $0.0367$ & 0.0367 \\
\addlinespace[1.9pt]
UNSW-NB15 v3 & Neural & 0.9979 & 0.9975 & 0.9960 & 0.9976 & $0.0004$ & $0.0014$ & $-0.0016$ & $0.0003$ & 0.0017 \\
 & Trees & 1.0000 & 0.9999 & 0.9975 & 0.9988 & $0.0001$ & $0.0023$ & $-0.0013$ & $0.0012$ & 0.0024 \\
\bottomrule
\end{tabular*}
\end{table*}

\begin{table*}[!p]
\caption{Multiclass Classification. Scores Refer to \macro{} Including the Benign Class}
\label{tab:multi}
\centering\footnotesize\setlength{\tabcolsep}{3pt}\renewcommand{\arraystretch}{1.11}
\begin{tabular*}{\linewidth}{@{\extracolsep{\fill}}llrrrrrrrrr@{}}
\toprule
 & & \multicolumn{4}{c}{Median score} & \multicolumn{3}{c}{Adjacent drop} & \multicolumn{2}{c}{Losses} \\
\cmidrule(lr){3-6}\cmidrule(lr){7-9}\cmidrule(l){10-11}
Release & Family & Raw & A1 & A2 & A3 & $d_1$ & $d_2$ & $d_3$ & $N$ & $L$ \\
\midrule
BoT-IoT v1 & Neural & 0.4432 & 0.7009 & \textemdash & \textemdash & $-0.2473$ & \textemdash & \textemdash & $-0.2473$ & 0.0000 \\
 & Trees & 0.5418 & 0.3133 & \textemdash & \textemdash & $0.1852$ & \textemdash & \textemdash & $0.1852$ & 0.1852 \\
\addlinespace[1.9pt]
CICIDS2018 v1 & Neural & 0.6517 & 0.2740 & \textemdash & \textemdash & $0.3320$ & \textemdash & \textemdash & $0.3320$ & 0.3320 \\
 & Trees & 0.2337 & 0.1590 & \textemdash & \textemdash & $0.1510$ & \textemdash & \textemdash & $0.1510$ & 0.1510 \\
\addlinespace[1.9pt]
ToN-IoT v1 & Neural & 0.7292 & 0.4774 & \textemdash & \textemdash & $0.2474$ & \textemdash & \textemdash & $0.2474$ & 0.2474 \\
 & Trees & 0.3352 & 0.2829 & \textemdash & \textemdash & $0.0523$ & \textemdash & \textemdash & $0.0523$ & 0.0523 \\
\addlinespace[1.9pt]
UNSW-NB15 v1 & Neural & 0.4549 & 0.2921 & \textemdash & \textemdash & $0.1598$ & \textemdash & \textemdash & $0.1598$ & 0.1598 \\
 & Trees & 0.3069 & 0.2125 & \textemdash & \textemdash & $0.0944$ & \textemdash & \textemdash & $0.0944$ & 0.0944 \\
\addlinespace[1.9pt]
BoT-IoT v2 & Neural & 0.7343 & 0.6758 & 0.6725 & \textemdash & $0.0606$ & $0.0028$ & \textemdash & $0.0626$ & 0.0626 \\
 & Trees & 0.6130 & 0.4506 & 0.3710 & \textemdash & $0.1545$ & $0.0796$ & \textemdash & $0.2341$ & 0.2341 \\
\addlinespace[1.9pt]
CICIDS2018 v2 & Neural & 0.7077 & 0.6987 & 0.7908 & \textemdash & $0.0090$ & $-0.0921$ & \textemdash & $-0.0843$ & 0.0090 \\
 & Trees & 0.1657 & 0.1704 & 0.2631 & \textemdash & $-0.0030$ & $-0.0927$ & \textemdash & $-0.0824$ & 0.0000 \\
\addlinespace[1.9pt]
ToN-IoT v2 & Neural & 0.7765 & 0.5216 & 0.5209 & \textemdash & $0.2529$ & $-0.0049$ & \textemdash & $0.2551$ & 0.2610 \\
 & Trees & 0.6742 & 0.3583 & 0.4875 & \textemdash & $0.3159$ & $-0.1237$ & \textemdash & $0.1175$ & 0.3159 \\
\addlinespace[1.9pt]
UNSW-NB15 v2 & Neural & 0.5070 & 0.3327 & 0.3429 & \textemdash & $0.1733$ & $-0.0092$ & \textemdash & $0.1590$ & 0.1760 \\
 & Trees & 0.3090 & 0.3520 & 0.2274 & \textemdash & $-0.0430$ & $0.0916$ & \textemdash & $0.1019$ & 0.1449 \\
\addlinespace[1.9pt]
BoT-IoT v3 & Neural & 0.8803 & 0.8376 & 0.8875 & 0.9132 & $0.0405$ & $-0.0514$ & $-0.0249$ & $-0.0177$ & 0.0541 \\
 & Trees & 0.3163 & 0.5892 & 0.3773 & 0.7021 & $-0.1804$ & $0.0175$ & $-0.3145$ & $-0.3858$ & 0.0736 \\
\addlinespace[1.9pt]
CICIDS2018 v3 & Neural & 0.8504 & 0.8111 & 0.8869 & 0.6343 & $0.0318$ & $-0.0735$ & $0.2545$ & $0.2198$ & 0.2782 \\
 & Trees & 0.2628 & 0.5091 & 0.4324 & 0.1862 & $-0.0010$ & $-0.0001$ & $0.2420$ & $0.1903$ & 0.2420 \\
\addlinespace[1.9pt]
ToN-IoT v3 & Neural & 0.9197 & 0.9232 & 0.9744 & 0.7095 & $0.0095$ & $-0.0522$ & $0.2653$ & $0.2205$ & 0.2760 \\
 & Trees & 0.3162 & 0.3805 & 0.2043 & 0.5686 & $0.0094$ & $0.0263$ & $-0.3643$ & $-0.2524$ & 0.1496 \\
\addlinespace[1.9pt]
UNSW-NB15 v3 & Neural & 0.3773 & 0.3411 & 0.3866 & 0.3384 & $0.0549$ & $-0.0445$ & $0.0488$ & $0.0382$ & 0.1042 \\
 & Trees & 0.2986 & 0.3254 & 0.3230 & 0.3225 & $-0.0268$ & $0.0325$ & $0.0901$ & $-0.0239$ & 0.0902 \\
\bottomrule
\end{tabular*}
\end{table*}

\end{document}